\documentclass[11pt]{article}

\usepackage[a4paper,margin=1in]{geometry}
\usepackage{amsmath,amssymb,amsthm,mathtools}
\usepackage{mathrsfs}
\usepackage{bm}
\usepackage{enumitem}
\usepackage{microtype}
\usepackage[numbers]{natbib}
\usepackage{authblk}
\usepackage[hidelinks]{hyperref}

\theoremstyle{plain}
\newtheorem{theorem}{Theorem}
\newtheorem{proposition}{Proposition}
\newtheorem{lemma}{Lemma}

\theoremstyle{definition}
\newtheorem{definition}{Definition}
\theoremstyle{remark}
\newtheorem{remark}{Remark}

\DeclareMathOperator{\Var}{Var}

\newcommand{\Pp}{\mathcal P}

\newcommand{\E}{\mathbb E}
\newcommand{\R}{\mathbb R}
\newcommand{\N}{\mathbb N}

\newcommand{\eff}{\mathrm{eff}}
\newcommand{\iid}{\stackrel{\mathrm{iid}}{\sim}}
\newcommand{\TV}{\mathrm{TV}}
\newcommand{\1}{\mathbf 1}
\DeclarePairedDelimiter{\norm}{\lVert}{\rVert}

\title{Endogenous Augmentation of RCTs: Some Asymptotic and Finite-Sample Aspects}
\author[1]{Fran\c cois Petit}
\author[2]{Rapha\"el Porcher}
\author[2]{Viet-Thi Tran}

\affil[1]{Université Paris Cité and Université Sorbonne Paris Nord, Inserm, INRAE, Centre for Research in Epidemiology and Statistics (CRESS), 75004, Paris, France}

\affil[2]{Centre d’Épidémiologie Clinique, Hôpital Hôtel-Dieu, Assistance Publique-Hôpitaux de Paris (AP-HP), Université Paris Cité and Université Sorbonne Paris Nord, Inserm, INRAE, Centre for Research in Epidemiology and Statistics (CRESS), 75004, Paris, France}

\date{}

\begin{document}
\maketitle
\setcounter{tocdepth}{1}

\begin{abstract}
We study endogenous augmentation of randomized clinical trials, in which virtual controls are generated using only observed control patients, without incorporating any external information. We show that the original and augmented experiments have the same attainable risk functions at each sample size when randomized decision rules are allowed and that under mild regularity assumptions statisfied for the estimation of the average treatment effect, any regular estimator in the augmented experiment has a regularity scale of at most order $\sqrt{n}$ and that the two experiments share the same asymptotic efficiency bound.
\end{abstract}

\section{Introduction}

One of the key difficulties in conducting randomized controlled trials is the recruitment of patients. It has been estimated that 20\%--30\% of trials failed to reach their planned sample size and that recruitment difficulties are among the leading causes of premature discontinuation of RCTs \cite{Carlisle2015accrual,speich2025nonregistration,jacques2022recruitment}. This situation has led to considerable interest in the use of generative AI techniques to augment the control arms of randomized controlled trials. One family of augmentation approaches, often called “virtual controls,” aims to generate artificial patient records in order to reproduce the control-arm data that would have been observed had control participants been recruited. One of the key distinctions between these methods is the type of exogenous information they use to generate virtual patient records, beyond the information provided by participants already recruited into the trial. Here we focus on a class of virtual control methods that we call endogenous augmentation methods because they use only information from patients already recruited into the trial. We stress that methods that use pretrained models or rely on symmetries in the distribution of patient records (e.g., invariance under the action of $SE(2)$ on images or $SE(3)$ on solids) fall outside this category. The former introduce external information through the data used for pretraining, while the latter introduce structural information through the assumed symmetries. In other words, endogenous augmentation methods do not inject external information in the generation of patient records. These methods have received some attention \cite{elkababji2025augmenting}, and several papers have empirically illustrated the pitfalls of this type of approach \cite{chassat2025toward,fernandes2025evaluating}.

We establish that endogenous augmentation preserves the set of attainable finite-sample risks when randomized decision rules are allowed. This follows from the Blackwell equivalence of the original and augmented experiments, in the sense of decision theory. In other words, endogenous augmentation cannot lead to any information gain. We then give an upper bound on the regularity scale when the pathwise derivative is nonzero and a lower bound on the variance of regular limit distributions of the augmented distribution which unsurprisingly happen to be the same than those of the original experiment. Endogenous augmentation could also show an algorithmic benefit in constructing better estimator. However the optimal performance bounds can be attained using AIPW without endogenous augmentation.

\section{Distances between probability measures}
We will use several distances between probability measures. We recall their definitions as well as a few classical inequalities. See \cite[Chapter~2]{Tsybakov}.

Let $P$ and $Q$ be two probability measures and let $\mu$ be a $\sigma$-finite measure dominating $P$ and $Q$. We write $p$ and $q$ for their respective densities with respect to $\mu$. The Hellinger distance between $P$ and $Q$ is
\begin{equation*}
  H(P,Q)=\norm{\sqrt{p}-\sqrt{q}}_{L_2(\mu)}
\end{equation*}
and the total variation distance is
\begin{equation*}
\norm{P-Q}_{\TV}=\sup_{A \, \textnormal{measurable}}|P(A)-Q(A)|.
\end{equation*}
We have the following classical inequalities.
\begin{equation} \label{ineq:hellprod}
H(P^{\otimes n}, Q^{\otimes n}) \leq \sqrt{n} H(P,Q)
\end{equation}
and 
\begin{equation} \label{ineq:TV_hell}
\norm{P-Q}_\TV \leq  H(P,Q).
\end{equation}

\section{Experiments}

We consider a randomized controlled trial (RCT) in which virtual controls are generated from the observed trial data. 

The space of patients characteristics $(\mathcal{X},\mathcal{B}_\mathcal{X})$ and the space of possible outcomes $(\mathcal{Y},\mathcal{B}_\mathcal{Y})$ are Borel standard spaces.
We consider the Borel standard space $(\mathcal O,\mathcal F)$, where $\mathcal O=\mathcal X\times\{0,1\}\times\mathcal Y$ and $\mathcal{F}$ is the Borel $\sigma$ algeba generated by $\mathcal{B}_\mathcal{X} \times 2^{\{0,1\}} \times \mathcal{B}_\mathcal{Y}$. For each participant, we observe $O=(X,A,Y) \in \mathcal{O}$ . Here, $X$ denotes the baseline (pre-assignement) covariates, $A$ the treatment assignment, and $Y$ the outcome. We code assignment to the control and experimental arms as $A=0$ and $A=1$, respectively. Treatment assignement is independent of the baseline covariates $X$ and follows a Bernoulli distribution with parameter $p \in (0,1)$. The outcome $Y$ takes values in $[0,1]$.

Let $\mathcal P$ be the set of observed-data laws satisfying the above conditions. The probability $p$ of assignement to the experimental group is fixed across $\mathcal{P}$, the marginal law of $X$ and the conditional law of $Y$ given $(X,A)$ are otherwise unrestricted.

Let $\Pp$ be a set of probability measures on $(\mathcal O,\mathcal F)$. For $P\in\Pp$, let $O_{1:n}=(O_1,\ldots,O_n)$ denote the observed trial sample, with $O_1,\ldots,O_n\iid P$. Let $\mathcal O_0=\mathcal X\times\{0\}\times\mathcal Y$ be the space of control subjects, equipped with the trace of $\mathcal F$. The augmentation procedure generates $M_n \in \N$ virtual controls. The count may be fixed in advance, determined by the observed controls, or randomized. The output is
\[
  Z_n=\bigl(M_n,(W_{n,j})_{1 \leq j \leq M_n}\bigr)
  \in \mathcal Z
  :=\bigsqcup_{m=0}^{\infty}\bigl(\{m\}\times\mathcal O_0^m\bigr).
\]
We equip $\mathcal Z$ with the disjoint-union $\sigma$-algebra $\mathcal G$ induced by the product $\sigma$-algebras on
$\mathcal O_0^m$. The component for $m=0$ represents an empty dataset.

The augmentation procedure uses the observed control records, listed in their original enrollement order. We denote it by
\[
  C_n(O_{1:n})=(O_i)_{1\le i\le n:\,A_i=0}.
\]
This tuple takes values in $\mathcal C=\bigsqcup_{k=0}^n\mathcal O_0^k$, equipped with its disjoint-union $\sigma$-algebra. 

We model the augmentation procedure used to generate virtual controls from the observed controls  by a Markov kernel. Let $K_n\colon\mathcal C\times\mathcal G\to[0,1]$ be such a Markov kernel. All along this note we make the following assumption which characterize endogenous augmentation.\\
\par\noindent\textbf{Assumption:} The kernel $K_n$ is the same for every $P\in\Pp$.\\

For a realized trial sample $o_{1:n}=(o_1,\ldots,o_n)\in\mathcal O^n$, define
\[
  Q_n(B\mid o_{1:n})=K_n(B\mid C_n(o_{1:n})),\qquad B\in\mathcal G.
\]
Conditional on $O_{1:n}$, the output $Z_n$ has distribution
$Q_n(\cdot\mid O_{1:n})$. The joint distribution $P^{(n),+}$ of $(O_{1:n},Z_n)$ is
given by
\[
  P^{(n),+}(B)=\int_{\mathcal O^n}\int_{\mathcal Z}
  \1_B(o_{1:n},z)\,Q_n(\mathrm{d}z\mid o_{1:n})\,
  P^{\otimes n}(\mathrm{d}o_{1:n}),
  \qquad B\in\mathcal F^{\otimes n}\otimes\mathcal G.
\]

Note that we do not assume that the $(W_{n,j})_{1 \leq j \leq M_n}$ are independent.

\section{Blackwell equivalence}

We refer the reader to \cite[Chapter 2]{lecamyang2000asymptotics} for a detailed presentation of decision theory. A quick introduction is available in \cite{mariucci2016lecam}. For every $n \in \N$, we consider the original experiment $\mathcal{P}^{(n)}=\{P^{\otimes n}, P \in \mathcal{P}\}$ and the augmented experiment $\mathcal{P}^{(n),+}=\{P^{(n),+}, P \in \mathcal{P}\}$.

This first result is straightforward. Nonetheless, we formally state it and give a detailed proof. It shows in a precise sense that the original and augmented experiments contain the same quantity of information. For that purpose we rely on the notion of Blackwell equivalence \cite{blackwell1951comparison}. Blackwell equivalence means that for each sample size, the original and augmented experiments have the same attainable risk functions for any loss when randomized decision rules are allowed.

For $o_{1:n}\in\mathcal O^n$ and $B\in\mathcal F^{\otimes n}\otimes\mathcal G$,
define the augmentation kernel by
\begin{equation*}
  A_n^+(B\mid o_{1:n})
  =\int_{\mathcal Z}\1_B(o_{1:n},z)\,Q_n(\mathrm{d}z\mid o_{1:n}).
\end{equation*}
Conversely, for $(o_{1:n},z)\in\mathcal O^n\times\mathcal Z$ and
$A\in\mathcal F^{\otimes n}$, we define the restriction kernel by
\begin{equation*}
  R_n(A\mid o_{1:n},z)=\1_A(o_{1:n}).
\end{equation*}

\begin{proposition}\label{prop:equivalence}
For every $n$, the experiments $\mathcal{P}^{(n)}$ and $\mathcal{P}^{(n),+}$ are Blackwell equivalent.
\end{proposition}

\begin{proof}
By the definition of the augmented distribution, $A_n^+ P^{\otimes n}=P^{(n),+}$. Furthermore, the $O_{1:n}$-marginal of $P^{(n),+}$ is $P^{\otimes n}$, so
$R_n P^{(n),+}=P^{\otimes n}$. Both kernels are independent of $P$,
which proves Blackwell equivalence.
\end{proof}

 Augmentation may still be useful in constructing or computing an estimator. In the next section, we study the asymptotic properties of estimators based on the augmented data.

\section{Asymptotic properties}

In this section, we study the asymptotic properties of estimators built from the augmented experiment.

\subsection{Setup}

We will use classical notions of semiparametric statistics. We refer the reader to \cite{vandervaart1998asymptotic} for details.

We first define the model and the parameter we want to study on the original experiment.

 Let $P_0\in\Pp$. We consider the statistical mapping $\Psi:\Pp\to \R$. Our aim is to estimate the parameter $\psi_0=\Psi(P_0)$.  We consider a collection $\mathscr{S}$ of paths $t \mapsto P_t$ from a neighbourhood of zero in $[0, \infty)$ with values in $\mathcal{P}$ and differentiable in quadratic mean (DQM). We denote by $\dot{\mathcal{P}}$ the tangent set associated with $\mathscr{S}$, namely the set of score functions associated with these paths. We assume that  $\dot{\mathcal{P}}$ is a convex cone of $L^0_2(P_0)$ and denote by $\mathcal{H}$ the closure of the linear span of $\dot{\mathcal{P}}$ in $L^0_2(P_0)$. We further assume that the mapping $\Psi$ is differentiable at $P_0$ with respect to the collection of paths $\mathscr{S}$ and denote by $\dot{\Psi}_0 \colon \mathcal{H} \to \R$ its continuous linear derivative at $P_0$. Finally, we denote by $\varphi_{\eff} \in  \mathcal{H}$ the efficient influence function of $\Psi$.

We now define the corresponding models and parameters for the original and augmented experiments.

For every $n\geq 1$, the corresponding models are
\begin{equation*}
\Pp^{(n)}=\{ P^{\otimes n} \mid P \in \Pp \}, \qquad
\Pp^{(n),+}=\{ P^{(n),+} \mid P \in \Pp \},
\end{equation*}
where $P^{(n),+}=A_n^+ P^{\otimes n}$. The corresponding parameters are given by
\begin{equation*}
\Psi^{(n)}(P^{\otimes n})=\Psi(P), \qquad
\Psi^{(n),+}(P^{(n),+})=\Psi^{(n)}(R_n P^{(n),+}), \qquad P\in\Pp.
\end{equation*}
These parameters are well-defined since $P$ is the first marginal of $P^{\otimes n}$ and $R_n P^{(n),+}=P^{\otimes n}$.

For $(P_t)_t \in \mathscr{S}$, the corresponding path in $\Pp^{(n),+}$ is $t \mapsto P_t^{(n),+}=A_n^+ P_t^{\otimes n}$. We denote this class of paths $\mathscr{S}^{(n),+}$. These paths are DQM. Indeed, $A_n^+$ preserves domination and if $P\ll Q$, then
\begin{equation*}
  \frac{d A_n^+ P^{\otimes n}}{d A_n^+ Q^{\otimes n}}(o_{1:n},z)
  =\frac{d P^{\otimes n}}{d Q^{\otimes n}}(o_{1:n})
\end{equation*}
almost surely under $A_n^+ Q^{\otimes n}$.

\subsection{The regularity scale}

The aim of this section is to show that endogenous augmentation cannot improve the regularity scale attainable from the original experiments. Theorem \ref{thm:scale} makes this precise. We start by precisely defining the notion of scale.

\begin{definition}
Let $T_n^+:\mathcal O^n\times\mathcal Z\longrightarrow\R$
be a statistics on the augmented experiment and$(a_n)_{n \in \N}$ be a sequence of positive numbers such that $a_n\to\infty$. The statistic $(T_n^+)_{n \in \N}$ is regular at scale $(a_n)_{n \in \N}$ at $P_0$ on the augmented experiments if
there is a probability distribution $L$ on $\R$ such that, for every family of augmented paths
$\bigl((P_t^{(n),+})_t\bigr)_{n\geq 1}$ induced by a single fixed path in $\mathscr{S}$,
with $(P_t^{(n),+})_t\in\mathscr{S}^{(n),+}$ for each $n$, and for every fixed $u\in[0,\infty)$ and $n$ sufficiently large,
\begin{equation}\label{eq:regularity}
    a_n \left( T_n^+(O_{1:n},Z_n)-\Psi^{(n),+}(P_{u/a_n}^{(n),+})\right)
  \stackrel{d}{\rightarrow} L \quad \textnormal{under} \; P_{u/a_n}^{(n),+}.
\end{equation}
\end{definition}

We will need the following technical lemma.

\begin{lemma}\label{lem:bigOH}
Let $t \mapsto P_t$ be a path in $\mathscr{S}$. Then, $H(P_{1/a_n},P_0) \in O(1/a_n)$.
\end{lemma}
\begin{proof}
Let $g$ be the score function at zero of the path $t \mapsto P_t$. 
First, notice that for every $t$, the measures $P_t$ and $P_0$ are dominated by the measure $\mu=P_t+P_0$. So for a fixed $t$ we work in $L_2(P_t+P_0)$. Denote by $p_t$ and $p_0$ the densities with respect to $\mu$ (omitting in the notation the dependence with respect to the change of dominating measure). Set
\begin{equation}\label{eq:remainder}
r_t=\sqrt{p_t}-\sqrt{p_0}-\frac{1}{2}\,t \, g \sqrt{p_0}.
\end{equation}
Applying the norm $\norm{\cdot}_{L_2(\mu)}$ and the reverse triangle inequality to \eqref{eq:remainder}, we get
\begin{align*}
| \norm{\sqrt{p_t}-\sqrt{p_0}}_{L_2(\mu)}- \frac{1}{2}\, | t | \norm{ g \sqrt{p_0}}_{L_2(\mu)} | &\leq \norm{r_t}_{L_2(\mu)}
\end{align*}
that is
\begin{align}\label{ineq:Hell_zero}
| H(P_t,P_0) -\frac{1}{2}|t|\norm{ g }_{L_2(P_0)} | & \leq \norm{r_t}_{L_2(\mu)}.
\end{align}
This implies that
\begin{equation*}
H(P_t,P_0)   \leq \norm{r_t}_{L_2(\mu)} +\frac{1}{2} |t| \norm{ g }_{L_2(P_0)}
\end{equation*}
Since $t \mapsto P_t$ is DQM, it follows that $\norm{r_t}_{L_2(\mu)} \in o(|t|)$. Hence, setting $t=1/a_n$, it follows that $|H(P_t,P_0) | \in O(1/a_n)$. 
\end{proof}

\begin{theorem}\label{thm:scale}
Suppose $T^+_n$ is regular at scale $(a_n)_{n \in \N}$ at $P_0$ on the augmented experiments in the sense of \eqref{eq:regularity}. If $\dot{\Psi}_{P_0} \neq 0$, then $a_n \in O(\sqrt{n})$.
\end{theorem}

\begin{proof}
 Suppose for contradiction that $a_n/\sqrt{n}$ is unbounded.Without loss of generality, we can assume that $a_{n}/\sqrt{n} \to \infty$.

Our strategy is to show  that the above assumption implies that the sequence
\begin{align*}
X_n= a_n \left(T_n^+(O_{1:n},Z_n))-\Psi^{+}(P_0)\right) 
\end{align*}
converges weakly to different limits under the same alternative.

Since $\dot{\Psi} \neq 0$ and $\mathcal{H}$ is the closure of the linear span of $\dot{\mathcal{P}}$, the linearity and continuity of $\dot{\Psi}$ imply that there exists a path $(P_t)_{t} \in \mathscr{S}$ with score  $g \in \dot{\mathcal{P}}$ such that $\dot{\Psi}(g) \neq 0$. We let $t \mapsto P_t$ be such a path and set $c=\dot{\Psi}^{+}(g)$.

\begin{enumerate}[label=(Step \arabic*), leftmargin=*]
  \item  It follows from the regularity assumption that $X_n$ converges weakly to $L$ under $P^{(n),+}_0$.  We now show that under $P^{(n),+}_{1/a_n}$, $X_n$ converges weakly to $L$. For any Borel set $B$ with $L(\partial B)=0$, we have
\begin{align*}
|P^{(n),+}_{1/a_n}(X_n \in B)-L(B)| & \leq |P^{(n),+}_{1/a_n}(X_n \in B)-P^{(n),+}_{0}(X_n \in B)| + |P^{(n),+}_{0}(X_n \in B)-L(B)|\\
& \leq \norm{P^{(n),+}_{1/a_n}-P^{(n),+}_0}_{\TV} + \underbrace{|P^{(n),+}_{0}(X_n \in B)-L(B)|}_{\text{converges to zero by the portmanteau theorem}}
\end{align*}
Moreover,
\begin{align*}
\norm{P^{(n),+}_{1/a_n}-P^{(n),+}_0}_{\TV}=\norm{P^{\otimes n}_{1/a_n}-P^{\otimes n}_0}_\TV \leq \sqrt{n} H(P_{1/a_n},P_0).
\end{align*}
Along the chosen subsequence $\sqrt{n}/ a_n \underset{n \to \infty}{\longrightarrow}0$ and by Lemma \ref{lem:bigOH}, $H(P_{1/a_n},P_0) \in O(1/a_n)$. It follows that $\norm{P^{(n),+}_{1/a_n}-P^{(n),+}_0}_{\TV}$ converges to $0$. Consequently, $P^{(n),+}_{1/a_n}(X_n \in B) \to L(B)$. By the portmanteau theorem, this implies that $X_n$ converges weakly to $L$ under $P^{(n),+}_{1/a_n}$.

\item We now show that under $P^{(n),+}_{1/a_n}$, $X_n$ converges weakly to $L \ast \delta_c$ with $c=\dot{\Psi}^{+}(g)$. Set 
\begin{align*}
Y_n=a_n\left( T_n^+(O_{1:n},Z_n)-\Psi^+(P^{(n),+}_{1/a_n}) \right).
\end{align*}
It follows from the regularity assumption on $T^+_n$ that $Y_n$ weakly converges to $L$ under $P^{(n),+}_{1/a_n}$.
We have 
\begin{align*}
X_n=Y_n+ a_n \left( \Psi^{+}(P^{(n),+}_{1/a_n})-\Psi^{+}(P_0^{(n),+})\right) 
\end{align*}
Since $\Psi^+$ is pathwise differentiable, we have 
\begin{align}
  a_n \left( \Psi^{+}(P^{(n),+}_{1/a_n})-\Psi^{+}(P_0^{(n),+})\right)=c+o(1)
\end{align}
 It follows from Slutsky's theorem that $X_n$ converges weakly to $L \ast \delta_c$ under $P^{(n),+}_{1/a_n}$.

 \item  By uniqueness of the weak limit, it follows that $L=L \ast \delta_c$. Since $c \neq 0$, this contradict the fact that $L$ is a Borel probability measure since all the intervals of the form $[k|c|,k+1|c|)$, $k \in \mathbb{Z}$ would have the same non-zero mass. This proves that $a_n \in O(\sqrt{n})$.
\end{enumerate}

\end{proof}

\subsection{Efficiency bound}

\begin{theorem}\label{thm:main}
Suppose $T_n^+$ is regular at scale $a_n$ with limit distribution $L$ and
$a_n/\sqrt n\to c\in(0,\infty)$.  Then 
\begin{enumerate}[label=(\roman*)]
  \item $T_n^+$ is $\sqrt n$-regular with limit distribution equal to that of $X/c$ for $X\sim L$.
  \item There is a probability distribution $M$ on $\R$ such that
\begin{equation}\label{eq:convolution}
  L=N(0,c^2\sigma^2_{\eff})*M,
\end{equation}
where $\sigma^2_{\eff}=\E_{P_0}[\varphi_{\eff}(O)^2]$ and
$N(0,c^2\sigma^2_{\eff})$ denotes the possibly degenerate Gaussian distribution
with variance $c^2\sigma^2_{\eff}$.
\item If $L$ has finite second moments, then
\begin{equation}\label{eq:covariance-bound}
  \operatorname{Var}(L)\geq c^2 \sigma^2_{\eff}.
\end{equation}
\end{enumerate}

\end{theorem}

\begin{proof}
\begin{enumerate}[label=(\roman*)]

  \item Let $T^+_n$ be a regular estimator at scale $a_n$ on the augmented experiment. Let $(P_t)_t$ be an element of $\mathscr{S}$. Let $u>0$ and set $t_n=u/\sqrt{n}$ and $t^\prime_n= cu/a_n$. We have, under $P^{(n),+}_{t_n}$
  \begin{align}\label{eq:master_scale}
  \sqrt{n} \left(T^+_n-\Psi^{+}(P^{(n),+}_{t_n}) \right)&=\dfrac{\sqrt{n}}{a_n} a_n \left(T^+_n-\Psi^{+}(P^{(n),+}_{t^\prime_n}) \right) + \sqrt{n} \left(\Psi^{+}(P^{(n),+}_{t^\prime_n}) - \Psi^{+}(P^{(n),+}_{t_n}) \right).
  \end{align}
  We study separately the behavior when $n$ goes to infinity of the terms 
  \begin{equation*}
  W_n = a_n \left(T^+_n-\Psi^{+}(P^{(n),+}_{t^\prime_n}) \right) \; \textnormal{under} \; P^{(n),+}_{t_n}
  \end{equation*}
  and
  \begin{equation*}
    b_n= \sqrt{n} \left(\Psi^{+}(P^{(n),+}_{t^\prime_n}) - \Psi^{+}(P^{(n),+}_{t_n}) \right)
  \end{equation*}

  We start with the sequence $(b_n)$. By pathwise differentiability of $\Psi^+$, for sufficiently small $t$,
  \begin{equation*}
  \Psi^+(P^{(n),+}_t)=\Psi^{(n),+}(P^{(n),+}_0)+ t \dot{\Psi^+}(g)+R(t)
  \end{equation*}
with $R(t) \in o(t)$. Since $t_n \in O(1/\sqrt{n})$, $t^\prime_n \in O(1/\sqrt{n})$, it follows that
\begin{align*}
b_n &= \sqrt{n} (t^\prime_n-t_n)\dot{\Psi^+}(g)+ \sqrt{n} R(t^\prime_n)- \sqrt{n} R(t_n).
\end{align*}
Moreover,
\begin{align*}
\sqrt{n} (t^\prime_n-t_n)=\sqrt{n} (\frac{cu}{a_n}-\frac{u}{\sqrt{n}}) \underset{n \infty}{\longrightarrow} 0, \quad \sqrt{n} R(t^\prime_n) \underset{n \infty}{\longrightarrow} 0, \quad \sqrt{n} R(t_n)  \underset{n \infty}{\longrightarrow} 0.
\end{align*}
Hence, $b_n  \underset{n \infty}{\longrightarrow} 0$.\\

We now study the behavior of $W_n$ under $P^{(n),+}_{t_n}$ when $n$ goes to infinity. Let $B$ be a Borel set in $\R$ with $L(\partial B)=0$. Then
\begin{align*}
|P^{(n),+}_{t_n}(W_n \in B) - L(B)| & \leq |P^{(n),+}_{t_n}(W_n \in B) - P^{(n),+}_{t^\prime_n}(W_n \in B)|+|P^{(n),+}_{t^\prime_n}(W_n \in B) - L(B)| \\
& \leq \norm{P^{(n),+}_{t_n}- P^{(n),+}_{t^\prime_n}}_{\TV} + |P^{(n),+}_{t^\prime_n}(W_n \in B) - L(B)|
\end{align*}
Since $T^+_n$ is regular at scale $a_n$, it follows that $|P^{(n),+}_{t^\prime_n}(W_n \in B) - L(B)|  \underset{n \infty}{\longrightarrow} 0$ by the portmanteau theorem.

Note that the measure $\mu=P_0+P_{t_n}+P_{t^\prime_n}$ dominates respectively $P_0$, $P_{t_n}$ and $P_{t^\prime_n}$.

\begin{align*}
   \norm{P^{(n),+}_{t_n}- P^{(n),+}_{t^\prime_n}}_{\TV} & =  \norm{P^{\otimes n}_{t_n}- P^{\otimes n}_{t^\prime_n}}_{\TV}\\
   & \leq H(P^{\otimes n}_{t_n}, P^{\otimes n}_{t^\prime_n})\\
   &\leq \sqrt{n} H(P_{t_n}, P_{t^\prime_n})
\end{align*}

Using inequality \eqref{ineq:Hell_zero} for $P_{t_n}$ and $P_{t^\prime_n}$, adding the two inequalities, and applying the triangle inequality gives
\begin{align*}
  H(P_{t_n},P_{t^\prime_n}) \leq \frac{1}{2}|t_n-t^\prime_n| \norm{g}_{L_2(P_0)}+ \norm{r_{t_n}}_{L_2(\mu)}+\norm{r_{t^\prime_n}}_{L_2(\mu)} \in o(1/\sqrt{n}).
\end{align*}
This implies that $\norm{P^{(n),+}_{t_n}- P^{(n),+}_{t^\prime_n}}_{\TV} \underset{n \infty}{\longrightarrow} 0$. Thus, $W_n$ converges weakly to $L$. 
If $X$ is a random variable such that $X \sim L$, then it follows from Equation \eqref{eq:master_scale} and Slutsky's theorem that $\sqrt{n} \left(T^+_n-\Psi^{+}(P^{(n),+}_{t_n}) \right)$ converges weakly to $X/c$ under $P^{(n),+}_{t_n}$ .

\item Let $L_0$ be the distribution of $X/c$ for $X\sim L$.
Define the probability kernel
\[
  \delta_n(B\mid o_{1:n})
  = A_n^+\bigl((T_n^+)^{-1}(B)\mid o_{1:n}\bigr) \quad \textnormal{for $B$ a Borel set in $\R$}.
\]
By Proposition~\ref{prop:equivalence}, $A_n^+P^{\otimes n}=P^{(n),+}$, so
\[
  \int_{\mathcal O^n}\delta_n(B\mid o_{1:n})\,P^{\otimes n}(\mathrm{d}o_{1:n})
  = P^{(n),+}(T_n^+\in B),\qquad P\in\Pp.
\]

Let $\lambda$ be the uniform probability measure on $[0,1]$. By
Kallenberg's randomization lemma \cite[Lemma~2.22]{kallenberg1997foundations}, there is a measurable
function $f_n:\mathcal O^n\times[0,1]\to\R$ such that $f_n(o_{1:n},U)$ has
distribution $\delta_n(\cdot\mid o_{1:n})$ for $U\sim\lambda$. 

Let $U_1,\ldots,U_n$ be i.i.d. with distribution $\lambda$ and independent of $O_{1:n}$. Then $\overline T_n=f_n(O_{1:n},U_1)$ is a statistic of the i.i.d. pairs $(O_i,U_i)$ and has the same distribution under $(P\otimes\lambda)^{\otimes n}$ as $T_n^+$ under $P^{(n),+}$ for every $P\in\Pp$. 

Here we are working in the product model $\overline{\mathcal{P}}=\{P \otimes \lambda \mid P \in \mathcal{P}\}$. A path $t \mapsto P_t$ in $\mathscr{S}$ with score $g$ corresponds in the product model to the path $t\mapsto P_t\otimes\lambda$ with score $(o,u)\mapsto g(o)$ since its DQM expansion is unchanged by the independent uniform coordinate. We denote the corresponding class of paths by $\overline{\mathscr{S}}$.   
 
Since $\Psi^{(n),+}(P^{(n),+})=\Psi(P)$, part~(i) implies that $\overline T_n$ is $\sqrt n$-regular for $\overline\Psi(P\otimes\lambda)=\Psi(P)$ along the
paths $t\mapsto P_t\otimes\lambda$, with limit distribution $L_0$.

The map $J \colon L_2(P_0) \to L_2(P_0 \otimes \lambda)$, $g\mapsto[(o,u)\mapsto g(o)]$ is an isometry. In particular  $\dot{\overline{\mathcal{P}}}=J(\dot{\mathcal{P}})$ and the tangent space of the product model is $J(\mathcal{H})$. Consequently, the efficient influence function of $\overline\Psi$ is
$(o,u)\mapsto\varphi_{\eff}(o)$ and its variance is $\sigma^2_{\eff}$.

Van der Vaart's convolution theorem \cite[Theorem~25.20]{vandervaart1998asymptotic} gives
$L_0=N(0,\sigma^2_{\eff})*M_0$ for some probability distribution $M_0$. Multiplying by $c$ gives \eqref{eq:convolution}, where $M$ is the distribution of $W$ for $W/c\sim M_0$.

\item Let $G \sim N(0,c^2\sigma^2_{\eff})$ be independent of $W$. Consider $X=G+W$. Then $X \sim L$. Since $W=X-G$, it has finite second moment. Hence,
\begin{align*}
\Var(X)&=\Var(W)+\Var(G) \geq c^2 \sigma^2_\eff
\end{align*} 
\end{enumerate}

\end{proof}

\subsection{Efficient estimation of the average treatment effect}
\label{sec:ate-efficiency}

Efficient estimation of the population average treatment effect (ATE) is a classical and well-studied problem. For instance, Robins, Rotnitzky, and Zhao \cite{robins1994estimation} developed the missing-data framework underlying augmented inverse probability weighting (AIPW), and Hahn \cite{hahn1998role} derived the ATE efficiency bounds. A comprehensive reference for the theory AIPW estimators is \cite{tsiatis2006semiparametric}.

Recall our notations, $O_i=(X_i,A_i,Y_i)\iid P_0$, where $A_i\in\{0,1\}$. Define the propensity score $e_0(x)=P_0(A=1\mid X=x)$ and the outcome regressions $m_{a,0}(x)=\E_{P_0}[Y\mid A=a,X=x]$ for $a=0,1$.
Under consistency $Y=Y(A)$, conditional mean exchangeability
$\E[Y(a)\mid A=a,X]=\E[Y(a)\mid X]$ for $a=0,1$, and overlap, the population average treatment effect is
\begin{equation*}
  \psi_0=\E[Y(1)-Y(0)]
        =\E_{P_0}[m_{1,0}(X)-m_{0,0}(X)].
\end{equation*}
Recall the following classical result.
\begin{proposition}[Efficiency of AIPW with parametric nuisance models]
\label{prop:ate-aipw-efficiency}
Suppose $\E_{P_0}[Y^2]<\infty$ and there is a constant $\epsilon>0$
such that $\epsilon\le e_0(X)\le 1-\epsilon$ almost surely. Let
$e(x;\alpha)$ and $m_a(x;\beta_a)$ be correctly specified parametric nuisance models of fixed dimension,
and suppose that there is an interior parameter
$\theta_0=(\alpha_0,\beta_{0,0},\beta_{1,0})$ such that
$e(X;\alpha_0)=e_0(X)$ and $m_a(X;\beta_{a,0})=m_{a,0}(X)$ almost surely
for both arms. Suppose the coefficients are estimated on the same
sample with $\widehat\theta-\theta_0=O_{P_0}(n^{-1/2})$.

With $\widehat e(x)=e(x;\widehat\alpha)$ and
$\widehat m_a(x)=m_a(x;\widehat\beta_a)$, define
\begin{equation}\label{eq:ate-aipw}
\widehat\psi_{\mathrm{AIPW}}
=\frac1n\sum_{i=1}^n
\left[
  \widehat m_1(X_i)-\widehat m_0(X_i)
  +\frac{A_i\{Y_i-\widehat m_1(X_i)\}}{\widehat e(X_i)}
  -\frac{(1-A_i)\{Y_i-\widehat m_0(X_i)\}}{1-\widehat e(X_i)}
\right].
\end{equation}
Let $h_\theta(O)$ denote the summand evaluated at $\theta$.
Assume $h_\theta(O)$ is twice continuously differentiable in $\theta$
almost surely on a neighborhood $U$ of $\theta_0$ and satisfies
\[
  \E_{P_0}\!\left[\norm{\nabla_\theta h_{\theta_0}(O)}^2\right]<\infty,
  \qquad
  \E_{P_0}\!\left[\sup_{\theta\in U}
    \norm{\nabla_\theta^2 h_\theta(O)}\right]<\infty .
\]
Then $\widehat\psi_{\mathrm{AIPW}}$ is asymptotically linear with influence curve
\[
  \varphi_{\eff}(O)=h_{\theta_0}(O)-\psi_0
\]
the influence function for the ATE in the randomized trial model. Therefore, it attains the semiparametric efficiency bound 
$\sigma_{\eff}^2=\E_{P_0}[\varphi_{\eff}(O)^2]$.
\end{proposition}

\begin{remark}
  \begin{enumerate}
  \item In the randomized-trial setting, one may replace the fitted propensity score \(\widehat e(X)\) in the AIPW estimator by the known assignment probability \(p\). Both choices yield the same influence function under the conditions of the proposition.
  \item The cross-fitted version of \eqref{eq:ate-aipw} allows machine-learning methods to estimate the propensity score and the outcome regressions. For each fold, the nuisance functions are fitted on the other folds and the AIPW
summands are evaluated on the held-out fold. Chernozhukov et al. show in \cite[Theorem~5.1]{Chernozhukov2018DML} that this estimator attains the same efficiency bound under their Assumption~5.1. In particular, the nuisance fits must be $L_2$-consistent and the product of the $L_2$ propensity and outcome regression errors must be $o_{P_0}(n^{-1/2})$.

\item Other estimator attain the efficiency bounds under appropriate regularity conditions such as the targeted maximum likelihood estimator (TMLE) \cite[Section~6.2]{vanderlaan2006targeted}.
  \end{enumerate}

\end{remark}

Endogenous augmentation preserves the set of attainable finite-sample risks when randomized decision rules are allowed. The original and augmented experiments share the same asymptotic efficiency bound for regular ATE estimation and  AIPW attains this bound in the original experiment under the conditions of Proposition~\ref{prop:ate-aipw-efficiency}. Hence, endogenous augmentation do not provide any gain regarding asymptotics properties.

The type of result presented here regarding the estimation of the ATE is available for several other pathwise differentiable causal estimands of the effect of an intervention, such as the risk ratio \cite{boughdiri25a} and allows to draw similar conclusions than those made for the ATE.

\section*{Acknowledgments}
The author would like to thank Alex Fernandes for useful conversations.

\section*{Funding}
Raphaël Porcher acknowledges support from the French Agence
Nationale de la Recherche as part of the “Investissements d’avenir” program, reference ANR-23-IACL-0008 (PR[AI]RIE-PSAI IA cluster). \\
This work was partially funded by the Agence Nationale de la Recherche, under the France 2030 program, as part of the PEPR Santé Numérique (project SMATCH, grant number ANR-22-PESN-0003).\\
This work was supported by the Fondation pour la Recherche Médicale, grant number Equipe FRM EQU202503020070.

\bibliographystyle{plainnat}
\bibliography{biblio}

\end{document}